\documentclass[aps,prl,twocolumn,superscriptaddress,amsmath,amssymb,nofootinbib]{revtex4-2}
\usepackage{graphicx}
\usepackage{hyperref}

\begin{document}

\title{QEDO: software for certified audits of decoder optimality}

\author{David Dentelski}

\email{Daviddentelski@gmail.com}
\noaffiliation               

\date{\today}

\begin{abstract}
How far is a quantum error-correcting decoder from the best possible one?
The optimal, coset maximum-likelihood error rate cannot be computed at useful
sizes, so decoders are compared only with one another. We introduce QEDO, an
open-source software package that gives a statistically certified upper bound
on the headroom of any fixed decoder: the fraction of its logical failures that
any decoder could avoid. On each simulated failure, it searches for competing
fault configurations and marks the failure with a probability chosen so that marked failures are no
more frequent than failures of the optimal decoder, even when the search is
incomplete. The marks also bound the optimal logical error rate
from below, so together with any decoder's error rate they give a certified
interval for it. QEDO treats the decoder as a black box, or audits only the
failed shots of a decoder run elsewhere, and accepts stabilizer codes and
circuit-level noise models written as Stim circuits, including correlated
channels with mutually exclusive outcomes. Applied to rotated surface, color, bivariate bicycle and hypergraph product codes, QEDO certifies, at 95\% confidence per setting, that Guided Frontier is within $6\%$ of optimal on the surface and color codes up to distance 7, while a better decoder could avoid at least $13\%$ to $68\%$ of the failures of
correlated matching, BP+OSD and Relay-BP, depending on the code.
\end{abstract}

\maketitle

\textit{Introduction.}---A fault-tolerant quantum computer relies on a
classical decoder, which infers from repeated stabilizer measurements which
logical correction to apply.  Many decoders now
compete on the same benchmarks, among them correlated
matching \cite{higgott2025sparse}, belief propagation with ordered-statistics
postprocessing (BP+OSD) \cite{panteleev2021degenerate, roffe2020decoding},
Relay-BP \cite{muller2025relay}, Tesseract \cite{beni2025tesseract} and Guided
Frontier \cite{leverrier2026gf}. They are ranked against one another. A ranking
does not tell how far the best of them is from the best possible decoder, and
therefore whether further work on decoding can still pay off.

The best possible decoder chooses, for each syndrome, the most probable logical
class. Computing this coset maximum-likelihood decision is $\#$P-hard in
general \cite{iyer2015hardness}. Its error rate is known exactly, or within
certified bounds, only for small circuits \cite{obrien2017density,
benois2026optimal, cheng2026exact}. Tensor-network and truncated-sum methods
estimate it for larger codes, without a guarantee on the neglected
terms \cite{bravyi2014efficient, agia2026cluster}. Certified benchmarks at the
size of bivariate bicycle codes exist for the single most likely fault
configuration \cite{banfi2026certified}, which is not the optimal decision when
many configurations explain the same syndrome. Bounds that hold for every
decoder can be built from pairs of fault configurations with the same syndrome
but different logical effects \cite{cheng2026certifying}. They are the quantum
counterpart of a classical bound that counts how often the decoded word is more
likely than the transmitted one \cite{lucas1998iterative, tal2015list}. Applied
to the whole code, such bounds lie orders of magnitude below the error rates
that decoders reach.

Here we bound the gap directly. For a fixed decoder and circuit-level noise
model, we give a statistically certified upper bound on the headroom: the
fraction of the decoder's logical failures that any decoder, including coset
maximum likelihood, could avoid. The bound uses only the failures that the
decoder makes in simulation. On each failure, a search looks for fault
configurations that explain the observed syndrome, both with the true logical
effect and with the decoder's choice. When the decoder's choice is comparably likely, the failure is marked with a
suitable probability. Marked
failures then occur no more often than failures of the optimal decoder, whatever
the search misses. The bound therefore stays valid when the search is
incomplete; a more complete search usually tightens it. Because marked failures
are rarer than failures of the optimal decoder, their rate also bounds the
optimal logical error rate from below, whichever decoder is audited. 

We implement the audit in QEDO, an open-source software package that works
with any decoder and any  noise model written as a Stim circuit \cite{qedo}. We apply it to
rotated surface and color code memories up to $d = 9$, to bivariate bicycle and
hypergraph product codes, and to lattice-surgery operations. At distance up to 7
and physical error rate $0.3\%$, it shows that Guided Frontier is within $6\%$ of optimal on rotated surface and color code memories. Where the bound is loose, a
second decoder brackets the headroom from the other side.

\textit{Method.}---We fix a stabilizer circuit and a circuit-level noise model,
and use the detector error model produced by Stim \cite{gidney2021stim}. It lists
independent fault mechanisms, each occurring with a known probability and
flipping a known set of detectors and logical observables. A shot draws a fault
configuration $e$. It fixes the syndrome $s(e)$, the outcomes of all detectors,
and the logical sector $L(e)$, the values of all logical observables. The
decoder sees only $s$ and returns a guess $\hat{L}(s)$. Its logical error rate is
$R = P[\hat{L}(S) \neq L]$. The best any decoder can do is to choose, for every
$s$, the most probable sector. This coset maximum-likelihood decoder has error rate
\begin{equation}
  R^* = \sum_s \Big[ P(S=s) - \max_\ell P(S=s, L=\ell) \Big],
  \label{eq:Rstar}
\end{equation}
which is nonzero even in principle, because different faults can produce the
same syndrome but different logical sectors. Computing $R^*$ requires summing
over all fault configurations and is out of reach at useful sizes. We ask a
weaker question: what fraction of the decoder's failures could \emph{any}
decoder avoid? We call it the headroom,
\begin{equation}
  H = 1 - R^*/R .
  \label{eq:H}
\end{equation}
$H = 0$ means the decoder is optimal; $H \to 1$ means almost all of its
failures are avoidable.

\textit{Marking failures.}---Consider first a single logical qubit and a shot on
which the decoder fails. All fault configurations consistent with the observed
$s$ fall into two classes: $A$, with the true logical sector $L(e)$, which contains the
fault that actually occurred, and $B$, with the sector $\hat{L}(s)$ that the decoder chose. Let
$p_A$ and $p_B$ be their total probabilities jointly with $s$. At this $s$ an
optimal decoder loses $\min(p_A, p_B)$. The audit runs a search that sees only
$s$ and returns sets of configurations in each class. We use Guided
Frontier \cite{leverrier2026gf, leverrier2026frontier}, whose retained
configurations keep their exact probabilities, so the found masses obey
$f_A \le p_A$ and $f_B \le p_B$. We mark the failure if (i) the fault that
actually occurred is among those found in $A$, and (ii) an independent uniform
random number $u$ satisfies $u < f_B / f_A$.

\textit{Why marks bound the optimum.}---The joint probability that $s$ occurs
and the decoder fails is $p_A$. Given this, the actual fault is a configuration
in $A$ drawn in proportion to its probability. The search does not see it, so it
is among the found configurations with probability $f_A / p_A$. The joint
probability that $s$ occurs and the failure is marked is therefore
\begin{equation}
  p_A \cdot \frac{f_A}{p_A} \cdot \min\!\Big(1, \frac{f_B}{f_A}\Big)
  = \min(f_A, f_B) \le \min(p_A, p_B),
\end{equation}
the optimal decoder's loss at $s$. Summing over $s$ gives
$P(\text{marked}) \le R^*$. Marks occur only on failures, so
Eq.~\eqref{eq:H} gives
\begin{equation}
  H \le 1 - \frac{P(\text{marked})}{R} = P(\text{unmarked} \mid \text{failure}).
  \label{eq:bound}
\end{equation}
The search need not be complete. A configuration it misses lowers $f_A$ or
$f_B$ and can only remove marks. Missing mass in $A$ would inflate the ratio
$f_B/f_A$, but it lowers the chance that the actual fault is found by the same
factor. The bound therefore holds for any search that does not see the actual
fault; only its tightness depends on the search. The actual fault is used for
nothing but the membership test in (i): it never enters the search, the
likelihoods or the decoder.

\textit{From shots to a confidence bound.}---We run $N$ shots, audit each of the
$F$ failures and count the unmarked ones. Given $F$, that count is binomial
with probability $q = P(\text{unmarked} \mid \text{failure})$. A one-sided
Clopper--Pearson upper limit on $q$ \cite{clopper1934} is therefore an upper
confidence limit on $H$. The audit needs only the decoder's predictions, so it
applies to any decoder, and its cost grows with the number of failures rather
than the number of shots.

\textit{Refinements.}---Two refinements tighten the bound without changing
Eq.~\eqref{eq:bound}. First, with $k$ logical qubits the decoder chooses among $2^k$
sectors. The audit then compares the true sector with a single competitor, the
sector with the largest found mass, or the decoder's sector when the true sector is
itself the largest, and allocates found
probability so that no sector's probability is spent twice. The counted mass at
each $s$ still cannot exceed the optimal loss there. Second, a failure left
unmarked by the main search gets a further chance from searches restricted to a
small region of the circuit around the two competing explanations, using only
probability not already spent. Appendix~\ref{app:proof} gives the complete construction and
proof.

 \textit{Software.}---We implement the audit, with both refinements, in QEDO (Quantum Error-correction Decoder Optimality). It calls the decoder as a black box, or takes the failed shots of a decoder run elsewhere
together with the faults that caused them. It accepts any circuit that Stim
converts to a detector error model, and the bound refers to that model and to
its optimal decoder. Channels with mutually exclusive outcomes, such as
two-qubit Pauli channels and Stim's chains of correlated errors, enter as one
categorical variable each, with the same bound (Appendix~\ref{app:exclusive}).
Qubit loss found only at readout fits the same
form \cite{liu2026envelope,liu2026bmpe,guo2026envelopebp}: the possible loss times of
each qubit exclude one another. Appendix~\ref{app:loss} audits a decoder for this
noise.
Since the audit needs the actual fault behind each failure, it applies to
simulations, not to syndromes measured in an experiment.  

\textit{Check against the exact optimum.}--- We first test the bound where $R^*$
can be computed. On the rotated toric
code \cite{kitaev2003fault,bombin2007optimal}, with $d^2$ data qubits and two
logical qubits, at distances $d = 4$ and $6$, each data qubit independently suffers an $X$, $Y$ or
$Z$ error with probability $1/60$ each, and syndromes are measured perfectly.
Two decoders decoded the same 50{,}000 shots at each distance: a union-find
decoder \cite{lin2025union} and a research version of Guided Frontier. Their
brackets were computed, and the files hashed, before the exact optimum was
evaluated. All four brackets contained the true headroom. For union-find the
true $H$ was $9.98\%$ at $d = 4$, inside the bracket $[2.2\%, 11.8\%]$, and
$40.6\%$ at $d = 6$ (95\% interval $40.1$--$41.1\%$), inside
$[31.5\%, 44.6\%]$. For Guided Frontier the true $H$ was $1.7 \times 10^{-7}$ at
$d = 4$ and $4.1 \times 10^{-6}$ at $d = 6$ (95\% interval $0$--$4.7 \times 10^{-4}$), with ceilings of $0.25\%$ and $0.94\%$. The four brackets hold
simultaneously at 95\% confidence; their floors come from switching to the
other decoder, as explained below.

\begin{figure*}[t]
  \centering
  \includegraphics[width=\textwidth]{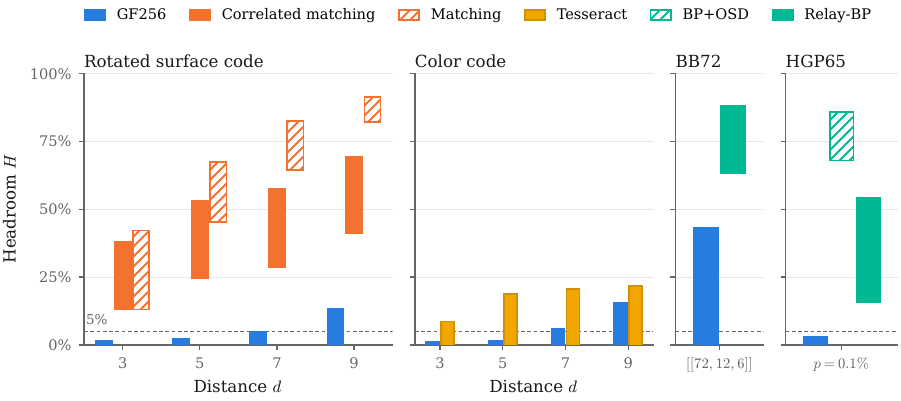}
  \caption{Headroom brackets at $p = 0.3\%$ on the distance ladder and BB72, and at
  $p = 0.1\%$ on HGP65. Each bar
  spans the values of $H$ allowed by the data. Its lower end is the floor
  $1 - R_{\mathrm{GF256}}/R$, a one-sided 95\% lower limit on paired shots
  (zero for GF256). Its upper end is the audit's 95\% upper limit. The dashed
  line marks $5\%$. GF256's failures are audited at search
  width $131{,}072$. For the other decoders, a failure counts as marked only if GF256
  made the same wrong choice and its failure was marked; all others count as unmarked,
  which keeps their ceilings valid but looser.
  In each setting all decoders run on the same shots, which end at the 300th
  GF256 failure.}
  \label{fig:ladder}
\end{figure*}

\textit{Distance ladder.}---We next audit memory experiments at physical error
rate $p = 0.3\%$, with depolarizing noise after every Clifford gate and before
each round, and flips of every reset and measurement, all with probability $p$.
The circuits are Stim's rotated surface code and XYZ color code memories with
$d$ rounds, $d = 3$ to $9$, the bivariate bicycle code
$[[72, 12, 6]]$ (BB72) \cite{bravyi2024high}, and the hypergraph product code with 65 data
qubits (HGP65) \cite{tillich2014quantum} at $p = 0.1\%$. In each setting we sampled shots until
GF256, the configuration of Guided Frontier that targets all detectors with
width 256, had 300 failures, and audited every failure with a search
width of $131{,}072$. On the same shots we ran correlated and plain matching on
the rotated surface code, Tesseract on the color code, Relay-BP on BB72, and BP+OSD and Relay-BP on HGP65.
For Tesseract we used its long-beam configuration (detector beam 20, beam
climbing, 21 detector orders), its most accurate setting.

Figure~\ref{fig:ladder} shows a bracket for every decoder: its upper end is
the audit's ceiling, its lower end a floor set by GF256, as explained below.
GF256 is certified within $6\%$ of optimal on the rotated surface and color
codes up to $d = 7$ and on HGP65. Its ceiling grows at $d = 9$ and on BB72,
where the search, not necessarily the decoder, becomes the limit. With its long
beam, Tesseract nearly matches GF256 on the color code, but is up to $55$ times
slower. Correlated matching, BP+OSD and Relay-BP are pinned far from the
optimum: a better decoder could avoid at least $13\%$ to $68\%$ of their failures.

A low ceiling is a certificate: no decoder can do much better. A high ceiling
is not, by itself, evidence of headroom, because it may reflect a weak decoder
or a search that misses the competing explanations. The audit is informative
even then, for two reasons.

First, it bounds the optimal error rate itself. Since
$P(\text{marked}) \le R^*$, a lower confidence limit on the fraction of all
shots that end in a marked failure is a lower limit on $R^*$, whichever decoder
was audited, and the error rate of any decoder is an upper limit. Together they
give a certified interval for the best logical error rate that any decoder can
reach on the circuit (Table~\ref{tab:rstar}). On the rotated surface code at
$d = 7$, $4.5 \times 10^{-4} \le R^* \le 5.9 \times 10^{-4}$ at 95\%
confidence.

Second, another decoder shows where the headroom lies. If decoder $D'$ fails
less often than decoder $D$ on the same shots, then $R^* \le R_{D'}$ and
$H_D \ge 1 - R_{D'}/R_D$. If the audit also certifies $D'$ with ceiling
$U_{D'}$, then $R_{D'} (1 - U_{D'}) \le R^* \le R_{D'}$, and
\begin{equation}
  1 - \frac{R_{D'}}{R_D} \le H_D \le 1 - (1 - U_{D'}) \frac{R_{D'}}{R_D} ,
  \label{eq:bracket}
\end{equation}
whatever the audit of $D$ itself gives. One decoder certified near optimal thus narrows the headroom of every other
decoder on the same setting. The ratio $R_{D'}/R_D$ is itself estimated, from
how often $D'$ also fails when $D$ fails and how often it fails alone; with $D'$ = GF256, a
one-sided 95\% lower limit on the left side is the floor in Fig.~\ref{fig:ladder}.
GF256 and the audit's search are both built on Guided Frontier, but this gives
GF256 no advantage: the marking rule is valid for any decoder, and the floor uses
only GF256's measured error rate, which bounds $R^*$ from above whoever designed
the decoder. For correlated matching on the rotated surface code at
$d = 7$, the observed rates in Eq.~\eqref{eq:bracket} give $37.5\%$ to
$40.5\%$; with the sampling uncertainty of $R_{D'}/R_D$ and $U_{D'}$ included,
the headroom lies between $27\%$ and $50\%$ at joint 95\% confidence.

\textit{Scope.}---The ladder covers memories under one noise model. An extended
benchmark of 60 further settings, fixed in advance, goes beyond it: to surface-code
logical operations \cite{horsman2012surface}, namely a transversal CNOT and a
lattice-surgery merge and split at distances 3 to 7, and a lattice-surgery CNOT at
distances 3 and 5;
to BB72 under higher and $Z$-biased noise; and to two further qLDPC codes
(Appendix~\ref{app:data}). As on the ladder, GF256 is certified near optimal in
many settings, 22 of the 60, including every distance-3 operation, while BP+OSD
is improvable in all 28 of its settings (Table~\ref{tab:campaign}). The audit
stays cheap: it examines only failures, and on the ladder it takes less than
$40\%$ of the decoding time (Fig.~\ref{fig:cost}). Exact optimal decoding, by
contrast, is feasible only for small codes such as the toric codes above.

What limits the audit is the search. When it misses competing explanations,
the ceiling is loose. This happens at larger distance and on larger codes,
where the probability of each sector is spread over very many configurations
and the search finds only a small part of it. On the gross code $[[144, 12, 12]]$ \cite{bravyi2024high} at $p = 0.3\%$, the
audit marked one of 156 GF256 failures, which leaves the question open. A wider
search helps where the search is the limit (Table~\ref{tab:width}), but the
width must be fixed before the audit: marks can be gained or lost when the
search changes, so taking each failure's best result across widths is not
valid.

\textit{Conclusion.}---We have shown how to bound, with statistical confidence,
the fraction of a decoder's failures that any decoder could avoid. The same marks bound the optimal logical error rate
itself from below, which gives a certified interval for the best error rate
any decoder can reach. The bound
uses only the decoder's own failures and a search for competing explanations
that need not be complete. At circuit level it certifies Guided Frontier
as near optimal on rotated surface and color code memories up to distance 7 and on
small logical operations. Combined with a second decoder, it pins down how far
matching, BP+OSD and Relay-BP are from optimal. Where no decoder is certified,
as for bivariate bicycle codes at higher noise and the gross code, the
question remains open; a stronger search could tighten the bound without affecting its validity.
QEDO makes the audit available for any decoder and any noise model that Stim
can describe, so that new decoders can be placed relative to the optimum and
not only relative to one another.

\textit{Data availability.}---The QEDO software is openly available~\cite{qedo}. The circuits, data and
scripts that produce every figure and table in this paper are in the repository.

\textit{Use of AI tools.}---Claude Opus 5.5 and 5.6 (Anthropic) were used to write the code in the repository, to produce the figures and tables, to formalize the proof for multiple logical sectors, and to help draft and edit the manuscript. ChatGPT Astra 6.3 (OpenAI) was used to improve the speed and memory use of the code. The author reviewed all results and text, and takes full responsibility for them and for the repository.    

\bibliography{refs}

\clearpage
\appendix
\setcounter{secnumdepth}{2}
\section{Construction and proof of the bound}
\label{app:proof}

This appendix defines the marking rule used in all audits and proves that
marked failures are no more frequent than failures of the optimal decoder,
$P(\text{marked}) \le R^*$, which gives Eq.~\eqref{eq:bound}. It then extends
the proof to the regional search and to noise channels with mutually exclusive
outcomes, states the confidence limit and describes
the numerical safeguards.

\textit{Notation.}---
Fix a syndrome $s$ and write $p_\ell = P(S=s, L=\ell)$ for
each logical sector $\ell$. We identify a class of configurations with its
sector, so $p_A$ and $p_B$ of the main text are $p_\ell$ for the two sectors
involved. At $s$ the decoder chooses $\hat{L} = \hat{L}(s)$, and the optimal
decoder chooses a sector $\ell^*$ with the largest $p_\ell$. The optimal loss at
$s$, the bracket in Eq.~\eqref{eq:Rstar}, is $\sum_{\ell \neq \ell^*} p_\ell$.

\textit{Searches.}---
Guided Frontier runs on $s$ twice, $d = 1, 2$, sweeping the
fault mechanisms in forward and in backward order. Run $d$ returns, for every
sector $\ell$, a set $\mathcal{F}_{d\ell}$ of found configurations with syndrome
$s$ and sector $\ell$, with found mass
\begin{equation}
  f_{d\ell} = \sum_{e \in \mathcal{F}_{d\ell}} P(e) \le p_\ell .
\end{equation}
Let $f_\ell = \max_d f_{d\ell}$; with a single run these are the $f_A$ and $f_B$
of the main text. The heuristics of the search decide which configurations are
kept, but not their probabilities. The sets depend only on $s$ and the detector
error model, never on the actual fault.

\textit{Competitor.}---
Let $\bar\ell$ be the sector with the largest found mass
$f_\ell$, the first one in case of ties. On a failure the true sector $A$
differs from $\hat{L}$. Its competitor $B$ is $\bar\ell$, or $\hat{L}$ if
$A = \bar\ell$. With one logical qubit there are only two sectors, and
$B = \hat{L}$ as in the main text.

\textit{Marking rule.}--- The competitor's found mass $f_B$ is spent on the two found
sets of $A$, the one with larger mass first. With remaining budget $r$,
initially $f_B$, the set $\mathcal{F}_{dA}$ receives the weight
$w_d = \min(1, r/f_{dA})$, and $r$ decreases by $w_d f_{dA}$. Hence
$\sum_d w_d f_{dA} \le f_B$. The failure is marked if $u < \pi(e)$, where
\begin{equation}
  \pi(e) = \max_d \, w_d \, \mathbf{1}[e \in \mathcal{F}_{dA}] .
  \label{eq:pi}
\end{equation}
With a single run, $\pi(e) = \mathbf{1}[e \in \mathcal{F}_A] \min(1, f_B/f_A)$,
the rule of the main text.

\subsection{Proof of the bound}

\textit{Lemma 1.} Let $C_\ell$ be the probability that $S = s$, $L = \ell$ and
the shot is a marked failure. Then $C_{\hat{L}} = 0$, and for a true sector
$A \neq \hat{L}$ with competitor $B$, $C_A \le \min(p_A, p_B)$.

\textit{Proof.} If $L = \hat{L}$ the decoder does not fail. If
$L = A \neq \hat{L}$ it always fails. Given $s$, the sets, weights and
competitor are fixed, so $\pi$ is a fixed function of the configuration, and
\begin{equation}
  C_A = \sum_{e:\, s(e) = s,\, L(e) = A} P(e)\, \pi(e) .
\end{equation}
Since $\pi \le 1$, $C_A \le p_A$. Since a maximum of nonnegative terms is at
most their sum, $C_A \le \sum_d w_d f_{dA} \le f_B \le p_B$. $\square$

\textit{Lemma 2.} $\sum_\ell C_\ell \le \sum_{\ell \neq \ell^*} p_\ell$.

\textit{Proof.} We pay each $C_\ell$ with a different term of the right-hand
side, using Lemma 1. Recall that the competitor of $\bar\ell$ is $\hat{L}$ and
that of every other sector is $\bar\ell$. Each $C_\ell$ with
$\ell \notin \{\ell^*, \bar\ell\}$ is paid by its own $p_\ell$; it remains to pay
$C_{\ell^*}$ and $C_{\bar\ell}$. (i) If $\ell^* = \hat{L}$, then
$C_{\ell^*} = 0$, and $C_{\bar\ell}$ is either zero ($\bar\ell = \ell^*$) or paid
by its own $p_{\bar\ell}$. (ii) If $\ell^* = \bar\ell \neq \hat{L}$, then
$C_{\bar\ell} \le p_{\hat{L}}$, which is otherwise unused because
$C_{\hat{L}} = 0$. (iii) If $\ell^* \neq \hat{L}$ and $\bar\ell = \hat{L}$, then
$C_{\bar\ell} = 0$ and $C_{\ell^*} \le p_{\hat{L}}$, which is otherwise unused.
(iv) If $\ell^*$, $\bar\ell$ and $\hat{L}$ are distinct, then
$C_{\ell^*} \le p_{\bar\ell}$ and $C_{\bar\ell} \le p_{\hat{L}}$, and neither
term pays anything else. $\square$

The argument treats the sector as a whole and assumes nothing about how the
individual logical observables are correlated. Summing Lemma 2 over $s$ gives
$P(\text{marked}) \le R^*$, and hence Eq.~\eqref{eq:bound}.

\subsection{Regional search}

A failure left unmarked gets a second chance that
spends only the part of $f_B$ left unused. Let $h = \sum_d w_d f_{dA} \le f_B$
and $\alpha = 1 - h/f_B$, with $\alpha = 1$ if $f_B = 0$. Choose a small set $J$
of fault mechanisms around the two competing explanations, using only $s$, $A$
and $B$. Group configurations by their assignment $z$ outside $J$. For each
group and direction, a search over the mechanisms in $J$ returns sets $\mathcal{F}_{dA}(z)$ and $\mathcal{F}_{dB}(z)$ of found
configurations of sectors $A$ and $B$, with found masses $f_{dA}(z)$ and
$f_{dB}(z)$; let $f_B(z) = \max_d f_{dB}(z)$. A configuration $e$ in group $z$
receives the score $\sigma_d(e) = \mathbf{1}[e \in \mathcal{F}_{dA}(z)]\, f_B(z)/f_{dA}(z)$,
or zero if $f_{dA}(z) = 0$. Then
\begin{equation}
  \sum_{e \in z} P(e)\, \sigma_d(e) = \mathbf{1}[f_{dA}(z) > 0]\, f_B(z) \le f_B(z),
\end{equation}
and $f_B(z)$ is at most the probability of sector $B$ within the group; summed over
groups, it is at most $p_B$. The failure is marked if
$u < \min\{1, \pi(e) + \alpha \bar\sigma(e)\}$, where $\bar\sigma$ averages
$\sigma_d$ over the two directions and three choices of $J$. The counted mass is
then at most $h + \alpha p_B \le (1 - \alpha) p_B + \alpha p_B = p_B$, so
Lemma 1, and with it Lemma 2, still holds. The actual fault's assignment outside
$J$ only selects its group; the bound sums over all groups, so this does not
bias it.

\subsection{Mutually exclusive outcomes}
\label{app:exclusive}

The detector error model treats fault mechanisms as independent. Some noise
channels have outcomes that exclude one another: a two-qubit Pauli channel
applies at most one of its 15 nontrivial Paulis, and a chain of correlated
errors (Stim's \texttt{E} and \texttt{ELSE\_CORRELATED\_ERROR}) fires at most
one of its members. Such a channel is a single categorical variable, a group,
whose outcome 0 means no fault. The QEDO software handles these channels
exactly. A configuration chooses one outcome in each group; its probability is
the product of the chosen outcomes' probabilities, and its syndrome and sector
are the sums modulo two of their effects. The proof above never uses the
independence of single mechanisms. The found masses are still sums of exact
configuration probabilities, the found sets still depend only on $s$, and the
actual configuration is still drawn in proportion to its probability within
its sector. The regional search groups configurations by the outcomes of the
groups outside $J$. Lemmas 1 and 2, and with them the bound, hold unchanged.
The software's tests compare the audit with exact optimal decoding on small
codes under such noise. All results in this paper except those of
Appendix~\ref{app:loss} use independent mechanisms only.

\subsection{Statistics and numerics}

Each bound is a one-sided Clopper--Pearson limit on the unmarked fraction
$P(\text{unmarked} \mid \text{failure})$. The floors and ceilings of
Fig.~\ref{fig:ladder} hold at 95\% for each setting and decoder separately;
when several bounds are reported together, the error probability of 5\% is divided among them. On
the distance ladder, shots were drawn in batches until GF256 had at least 300
failures, and each shot set is cut at its 300th. The limits remain valid under
this rule: each of them counts GF256 failures of a given kind among a given set
of shots, and more such failures can only end the run earlier. The floor
combines two such limits at $97.5\%$ each, on how often GF256 also fails when the
decoder fails and on how often GF256 fails alone. All rounding in the implementation lowers marking
probabilities, but rounding errors are not formally bounded, so the certificate
is numerical rather than formally verified.

\section{Additional data}
\label{app:data}

This appendix gives the certified intervals on the optimal error rate in the
settings of Fig.~\ref{fig:ladder}, the extended benchmark and the cost summarized in the
main text, the effect of the search width, and an audit under qubit loss.

\subsection{Optimal error rates}

Table~\ref{tab:rstar} lists the certified interval on $R^*$ in each setting of
Fig.~\ref{fig:ladder}. The lower limit uses $P(\text{marked}) \le R^*$ and
counts marked GF256 failures among all shots; the upper limit uses $R^* \le R$
for GF256. On most settings marked and failed shots differ by a few
percent, so the width of the interval reflects sampling: about 300 events fix
a rate to roughly $\pm 12\%$. More shots narrow the interval towards the gap
the audit leaves, which is larger on BB72 and at $d = 9$ on both the rotated
surface and the color code.

\begin{table}[h]
  \caption{95\% intervals on the optimal logical error rate $R^*$ in
  the settings of Fig.~\ref{fig:ladder}. Shots: up to the 300th GF256 failure.
  Marked: how many of the 300 failures are marked at width $131{,}072$. Lower
  limit: one-sided $97.5\%$ Clopper--Pearson limit on the fraction of shots with
  a marked failure. Upper limit: the same limit on the error rate of GF256.}
  \label{tab:rstar}
  \begin{ruledtabular}
  \begin{tabular}{lrrr}
    Setting & Shots & Marked & $R^*$ ($10^{-3}$) \\
    \hline
    Surface $d{=}3$ & 51\,930 & 299 & 5.13--6.47 \\
    Surface $d{=}5$ & 173\,511 & 298 & 1.53--1.94 \\
    Surface $d{=}7$ & 570\,413 & 292 & 0.455--0.589 \\
    Surface $d{=}9$ & 2\,682\,397 & 270 & 0.089--0.125 \\
    Color $d{=}3$ & 22\,207 & 300 & 12.0--15.1 \\
    Color $d{=}5$ & 31\,349 & 299 & 8.49--10.7 \\
    Color $d{=}7$ & 78\,472 & 289 & 3.27--4.28 \\
    Color $d{=}9$ & 177\,689 & 264 & 1.31--1.89 \\
    BB72 & 172\,429 & 185 & 0.92--1.95 \\
    HGP65\footnotemark[1] & 9\,901 & 296 & 26.6--33.9 \\
  \end{tabular}
  \end{ruledtabular}
  \footnotetext[1]{At $p = 0.1\%$; all other settings at $p = 0.3\%$.}
\end{table}

\subsection{Extended benchmark}

The extended benchmark covers hypergraph product codes with 34 and 65 data qubits, BB72
under uniform and $Z$-biased noise, a bivariate bicycle code with 90 data
qubits (BB90), and the surface-code logical operations of the main text. Both configurations of Guided Frontier decoded
every setting, BP+OSD-0 the 28 settings with qLDPC codes and plain matching the 24 surface-code settings it supports. Every failure of the two Guided Frontier configurations was audited at width
$8{,}192$, BP+OSD-0 and matching are bracketed by comparison with them, and all 172
brackets hold simultaneously at 95\% confidence.

\begin{table*}[t]
  \caption{The extended benchmark by test. Qubits: physical qubits of the circuit. $k$:
  logical observables. Verdicts for GF256 and GF-default as near optimal /
  unresolved / improvable. Ceiling: range of the 95\% ceilings of GF256.
  Baseline: BP+OSD-0 for qLDPC codes, plain matching for surface-code
  operations; range of the floor on its headroom.}
  \label{tab:campaign}
  \begin{ruledtabular}
  \begin{tabular}{lrrlrcrcr}
    Test & Qubits & $k$ & $p$ (\%) & Shots & GF256 & Ceiling (\%) & GF-default & Baseline floor (\%) \\
    \hline
    HGP, 34 data qubits       & 64  & 4  & 0.1--0.3 & 10\,000          & 6/0/0  & 1.0--4.0   & 1/5/0 & 31--53 \\
    HGP, 65 data qubits       & 121 & 9  & 0.1--0.3 & 5\,000           & 0/6/0  & 5.7--13.6  & 0/6/0 & 43--75 \\
    BB72                      & 144 & 12 & 0.4--0.6 & 10\,000--50\,000 & 0/10/0 & 16.7--100  & 0/6/4 & 64--98 \\
    BB, 90 data qubits        & 180 & 8  & 0.3--0.6 & 20\,000          & 0/2/4  & 97.8--100  & 0/6/0 & 97--99.5 \\
    Transversal CNOT, $d{=}3$ & 34  & 2  & 0.3, 0.5 & 10\,000          & 4/0/0  & 0.3--0.6   & 2/2/0 & 9--22 \\
    Transversal CNOT, $d{=}5$ & 98 & 2  & 0.3, 0.5 & 10\,000          & 2/2/0  & 2.2--11.5  & 0/4/0 & --- \\
    Transversal CNOT, $d{=}7$ & 194 & 2  & 0.3, 0.5 & 10\,000          & 0/4/0  & 12.3--53.2 & 0/4/0 & --- \\
    Merge and split, $d{=}3$  & 41  & 3  & 0.3, 0.5 & 10\,000          & 4/0/0  & 0.3--0.6   & 3/1/0 & 4--9 \\
    Merge and split, $d{=}5$  & 109 & 3  & 0.3, 0.5 & 10\,000          & 2/2/0  & 2.3--16.2  & 0/4/0 & 16--29 \\
    Merge and split, $d{=}7$  & 209 & 3  & 0.3, 0.5 & 10\,000          & 0/4/0  & 12.3--61.4 & 0/4/0 & 22--44 \\
    Surgery CNOT, $d{=}3$     & 65 & 2  & 0.3, 0.5 & 10\,000          & 4/0/0  & 0.5--2.6   & 4/0/0 & 2--8 \\
    Surgery CNOT, $d{=}5$     & 169 & 2  & 0.3, 0.5 & 10\,000          & 0/4/0  & 6.9--65.3  & 0/4/0 & 5--24 \\
  \end{tabular}
  \end{ruledtabular}
\end{table*}

Table~\ref{tab:campaign} summarizes the extended benchmark by test. Each test has an
$X$- and a $Z$-basis variant at every physical error rate; BB72 also has
$Z$-biased noise at $0.4\%$ and $0.5\%$. Verdicts use the simultaneous 95\%
brackets and a $5\%$ target. GF256 is certified near optimal, with a ceiling below $5\%$, in 22 of the 60
settings: all six on the smaller hypergraph product code and all distance-3
operations, plus four distance-5 operations. The ceiling rises with distance
and with the number of logical qubits. It exceeds $90\%$ only on the 90-qubit
bicycle code and on BB72 with biased noise, and in four of these eight settings
GF256 failed at most five times, so there the ceiling is limited by sampling
rather than by the search. BP+OSD-0 is certified improvable in all 28 of its
settings, by at least $30\%$ and up to $99.5\%$, and matching in 20 of 24. The
two configurations of Guided Frontier also bracket each other: GF256 is
certified improvable on the 90-qubit bicycle code at $p = 0.5\%$ and $0.6\%$,
where GF-default fails less often, and GF-default on BB72 with uniform noise
at the same rates.

\begin{table}[h]
  \caption{GF256 ceilings at search widths $8{,}192$ and $131{,}072$ on
  archived settings: physical error rate $p$, number of GF256 failures $F$,
  marked failures and ceilings at confidence $1 - 0.05/160$, the level of the
  archived study's 160 simultaneous comparisons.}
  \label{tab:width}
  \begin{ruledtabular}
  \begin{tabular}{lrrrrrr}
    & & & \multicolumn{2}{c}{Marked} & \multicolumn{2}{c}{$H \le$ (\%)} \\
    Setting & $p$ (\%) & $F$ & 8k & 131k & 8k & 131k \\
    \hline
    Superdense $d{=}7$\footnotemark[1] & 0.2 & 79  & 75  & 74  & 19.1 & 21.0 \\
    Superdense $d{=}9$\footnotemark[1] & 0.2 & 24  & 19  & 19  & 57.2 & 57.2 \\
    BB72                    & 0.4 & 313 & 181 & 184 & 52.0 & 51.0 \\
    BB72, $Z$-biased        & 0.5 & 336 & 288 & 297 & 21.8 & 18.7 \\
    Color $d{=}7$           & 0.3 & 358 & 346 & 346 & 7.9  & 7.9  \\
    Color $d{=}9$           & 0.5 & 218 & 153 & 169 & 41.3 & 33.3 \\
    HGP, 65 data qubits     & 0.3 & 402 & 355 & 373 & 18.1 & 12.7 \\
    Surface $d{=}7$         & 0.5 & 405 & 398 & 398 & 5.2  & 5.2  \\
    Surface $d{=}9$         & 0.7 & 131 & 104 & 113 & 34.7 & 26.6 \\
  \end{tabular}
  \end{ruledtabular}
  \footnotetext[1]{Color code with superdense syndrome extraction~\cite{gidney2023color}.}
\end{table}

\subsection{Cost}

\begin{figure}
  \centering
\includegraphics[width=\columnwidth]{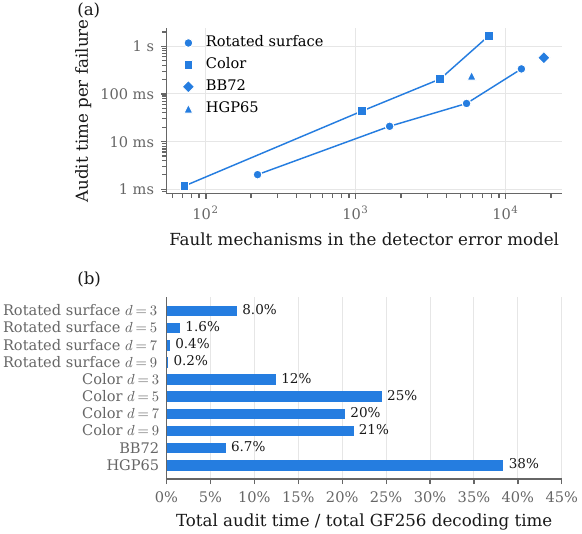}
  \caption{Audit cost on one core, at search width $131{,}072$, for the
  settings of Fig.~\ref{fig:ladder}. (a) Median audit time per failure against
  the number of fault mechanisms in the detector error model. (b) Total audit
  time over the total GF256 decoding time of the shots that produced the
  failures.}
  \label{fig:cost}
\end{figure}

The audit's time per failure grows with the size of the detector error model,
from about $1$\,ms to under $2$\,s (Fig.~\ref{fig:cost}). Because it examines
only failures, its total time is a fraction of the decoding time: $0.2\%$ to
$8\%$ on the rotated surface code, $12\%$ to $25\%$ on the color code and
$38\%$ on HGP65, where failures are frequent. At $d = 9$ on the rotated surface
code it spends about $0.3$\,s on each of 300 failures, while decoding the
$2.7 \times 10^6$ shots that produced them takes about $30$\,ms each.

\subsection{Search width}

Table~\ref{tab:width} audits all GF256 failures of
nine archived settings at two search widths. A wider search marks more failures where the search was the limit, lowering the ceiling from $18.1\%$ to $12.7\%$ on HGP65 and from $34.7\%$ to $26.6\%$ on the surface code at $d = 9$, and changes nothing where it was already sufficient. On superdense $d = 7$ one mark is lost, because the wider search keeps a different set of configurations. Each width gives a valid bound on its own.

\subsection{Qubit loss}
\label{app:loss}

A lost qubit is noticed only when it is read out, so the time of the loss is
unknown. The possible loss times of one qubit exclude one another, which makes
each qubit one exclusive group (Appendix~\ref{app:exclusive}). Its outcomes are
the loss times, each with the Pauli patterns the loss can then cause (the Pauli
envelope of Ref.~\cite{liu2026envelope}) and with the readout flag right or
wrong. The flags are detectors, so one circuit covers all loss patterns. The
optimal decoder is given only what the real one has: the flags, not the loss
times.

\begin{table}[t]
  \caption{Audit of BMPE under qubit loss, on rotated surface-code memories with
  $3d$ rounds. Half loss: total error rate $p=0.8\%$, half of it loss. Pure loss:
  $p=2\%$. Failure rates are those published in Ref.~\cite{liu2026bmpe}, from
  $100{,}000$ shots; ``at least'' compares the two. ``At most'' is the audit's
  95\% ceiling at search width $8{,}192$, from 239 to 628 BMPE failures in our own
  shots.}
  \label{tab:loss}
  \begin{ruledtabular}
  \begin{tabular}{llrrrr}
    & & \multicolumn{2}{c}{Failure rate (\%)} & \multicolumn{2}{c}{Improvement (\%)} \\
    Noise & $d$ & BMPE & Env.-MLE & at least & at most \\
    \hline
    Half loss & 5 & 3.13 & 2.60 & 17 & 23.9 \\
              & 7 & 1.42 & 1.08 & 24 & 37.8 \\
              & 9 & 0.64 & 0.40 & 38 & 63.2 \\
    Pure loss & 5 & 1.38 & 1.10 & 20 & 33.2 \\
              & 7 & 0.54 & 0.38 & 29 & 68.4 \\
              & 9 & 0.20 & 0.16 & 19 & 89.4 \\
  \end{tabular}
  \end{ruledtabular}
\end{table}

Table~\ref{tab:loss} audits belief matching with Pauli envelopes
(BMPE)~\cite{liu2026bmpe}, run from its public code, on the surface-code memories
of that paper. The paper also gives the failure rate of Envelope-MLE~\cite{liu2026envelope}, a much
slower integer program that finds the single most likely error. Envelope-MLE is
not optimal, but it shows how far BMPE can be improved at least; the audit shows
how far any decoder can improve it at most. The limit loosens with distance.

Our circuits use the noise model that both decoders assume. The simulator of
Ref.~\cite{liu2026bmpe} also removes the Pauli noise of gates that a lost qubit
skips. BMPE's failure rates in the two agree within statistical error.

\end{document}